\documentclass{biometrika}
\usepackage{amsmath,mathtools}
\usepackage{newtxtext}
\usepackage[subscriptcorrection]{newtxmath}
\usepackage{bm}
\usepackage{graphicx,booktabs,multirow,placeins}
\usepackage{algorithm}
\usepackage{algorithmic}

\usepackage{xcolor}
\usepackage{xurl}
\usepackage[colorlinks=true,linkcolor=blue,urlcolor=blue,citecolor=blue,filecolor=black]{hyperref}
\providecommand{\captionsetup}[1]{}
\makeatletter
\providecommand{\paragraph}{\@startsection{paragraph}{4}{\z@}{1ex plus .2ex}{-1em}{\normalfont\itshape}}
\makeatother

\newcommand{\E}{\mathbb E}
\newcommand{\Prb}{\mathbb P}
\newcommand{\Var}{\operatorname{Var}}

\newcommand{\R}{\mathbb R}
\newcommand{\F}{\mathcal F}
\newcommand{\one}{\mathbf 1}

\newcommand{\diag}{\operatorname{diag}}

\newcommand{\pool}{{\mathrm{pool}}}
\newcommand{\cur}{{\mathrm{epi}}}
\newcommand{\prof}{{\mathrm{prof}}}

\begin{document}
\makeatletter
\def\ps@plain{\firstpage{\thepage}\let\@mkboth\@gobbletwo
  \let\@oddhead\@empty\let\@evenhead\@empty
  \let\@oddfoot\@empty\let\@evenfoot\@empty}
\makeatother
\markboth{}{Anytime-valid inference and pooled efficiency for off-policy evaluation}
\title{Anytime-valid inference and pooled efficiency for off-policy evaluation in Markov models}

\author{Hongfu Gao}
\affil{Department of Statistics and Data Science,\\ National University of Singapore, Singapore.}
\author{Dingzi Guo}
\affil{Department of Statistics and Data Science,\\ National University of Singapore, Singapore.}
\author{Longguang Yu}
\affil{School of Management, Shandong University, China.}
\author{Wang Zhou$^{*}$}
\affil{Department of Statistics and Data Science,\\ National University of Singapore, Singapore.
\email{wangzhou@nus.edu.sg}}
\renewcommand{\printhistory}{}
\maketitle
{\renewcommand\thefootnote{}%
 \footnotetext{All authors contributed equally. Wang Zhou is the corresponding author.}%
 \renewcommand\thefootnote{$*$}%
}

\begin{abstract}
Off-policy evaluation often relies on data from several logging policies operating in a common Markov environment. Pooling can identify a target policy's value even when no single logging policy covers its trajectories, and can improve precision. A central challenge is to retain these efficiency gains under adaptive data collection and continuous monitoring. 
We develop an empirical likelihood approach to anytime-valid inference in finite-horizon Markov decision processes, using the Bellman equations as moment conditions. 
For logging schedules fixed in advance, we derive the semiparametric efficiency bound, show that our estimator attains it and quantify the variance reduction from pooling. 
To preserve anytime validity, we estimate the efficient direction for combining the moments using only past episodes, bet along this direction and profile the evidence over a time-uniform confidence set for the unknown action values.
The resulting confidence sequence for the policy value provides finite-sample simultaneous coverage under any predictable logging rule, without requiring knowledge of the logging probabilities or convergence of the pooled occupancy. 
Under stability conditions, the profiled log evidence agrees locally with fixed-sample profile empirical likelihood, up to a logarithmic penalty independent of the number of action values. 
Thus, the efficiency gains from pooling extend to continuous monitoring, with the same pooled variance governing fixed-sample precision and the asymptotic width of the confidence sequence.
Simulations and language-model routing replays demonstrate substantial width reductions over existing methods.

\end{abstract}

\begin{keywords}
Anytime-valid inference; Bellman equation; Confidence sequence; Empirical likelihood; Off-policy evaluation; Semiparametric efficiency.
\end{keywords}

\section{Introduction}\label{sec:intro}

Off-policy evaluation (OPE) estimates the value of a target policy from data collected under other policies, known as logging policies \citep{JiangLi2016,ThomasBrunskill2016,KallusUehara2020,KallusUehara2024}. In practice, data often come from several logging policies operating in a common environment. Pooling these data can improve the precision of OPE. In such settings, the logging policy used for each episode may depend on the outcomes of earlier episodes, as when an online service shifts queries between language-model routing policies in response to their observed performance. As data accumulate, analysts may monitor the evidence and stop collection once it is decisive. Such data-dependent stopping calls for anytime-valid inference \citep{HowardEtAl2021,RamdasEtAl2023}. In a finite-horizon Markov decision process, we use the pooled data to construct a confidence sequence for the value of a prespecified target policy, with simultaneous coverage over all sample sizes. The central questions are how much precision can be gained by pooling and how this gain can be retained under continuous monitoring.

Such pooling is possible because all logging policies act in the same environment. Their state--action visit frequencies may differ, but the conditional distribution of the reward and next state given the step, state and action is the same for all of them \citep{ChenEtAl2020,KallusSaitoUehara2021}. Logging policies can therefore complement one another. One may cover only the early steps of the target policy and another may cover only the later steps. Neither can then generate a complete target trajectory, but together they can cover every time--state--action cell the target policy visits, so that the pooled data identify its value. When several logging policies visit the same cell, pooling their observations can also improve estimation efficiency.

Combining sources that share conditional distributions is central to data fusion \citep{LiLuedtke2023}. For OPE with several logging policies, \citet{AgarwalEtAl2017} showed how importance weighting by their mixture can reduce variance in contextual bandits, where each episode involves a single decision. \citet{KallusSaitoUehara2021} derived the corresponding efficiency bound under stratified sampling and extended it to infinite-horizon OPE with independent transition samples, where it depends on the pooled state--action distribution. For finite-horizon OPE under a single logging policy, marginalizing over histories can reduce the variability of cumulative importance weights by replacing them with their conditional expectations given the current state and action
\citep{XieMaWang2019,YinWang2020}. \citet{KallusUehara2020} derived the efficiency bound in this setting, where the efficient weight on each Bellman residual depends on the ratio of target to logging state--action occupancies. However, these results do not directly characterize the semiparametric efficiency bound for OPE from finite-horizon trajectories generated by several logging policies. Nor do they quantify the variance that pooling across policies removes beyond what marginalizing over histories already achieves within each policy.

Continuous monitoring places additional constraints on how information can be pooled across logging policies. Asymptotic confidence intervals for policy values in adaptive experiments \citep{HadadEtAl2021,BibautEtAl2021} do not in themselves justify stopping when an interval first excludes a benchmark. For contextual bandits, off-policy confidence sequences based on sequential betting against candidate policy values \citep{Karampatziakis2021,WaudbySmith2024} permit such stopping. Applying these methods to multistep episodes through trajectory importance weighting, however, requires overlap along complete target trajectories and does not exploit the shared Markov structure across logging policies. Empirical likelihood \citep{Owen1988,QinLawless1994} offers a way to exploit this structure through moment conditions. Its applications to contextual bandits \citep{KarampatziakisEtAl2020} and Markov models \citep{DaiEtAl2020} focus on fixed-sample inference. The dual formulation of empirical likelihood selects the best constant bet using the entire sample \citep{Karampatziakis2021,OrabonaJun2023}, whereas anytime-valid inference by betting requires each bet to be chosen using only past episodes. To benefit fully from pooling, such predictable bets should also incorporate the efficient pooling weights. However, these weights depend on the pooled state--action occupancy, which is generally unknown when bets are placed and may depend on future policy choices under adaptive logging. The challenge is therefore to use predictable bets to construct an anytime-valid confidence sequence that retains the fixed-sample efficiency gain from pooling.

We develop an empirical likelihood approach to address the two central questions, treating the Bellman equations as moment conditions for the value and action values of the target policy. These moments allow us to pool observations within each time--state--action cell without requiring overlap along complete target trajectories. They do not involve the logging probabilities and, at the true parameter, have mean zero given past episodes under any predictable logging rule. Our fixed-sample analysis identifies the efficient direction for combining these moments into a single score, with weights determined by the ratios of target to pooled state--action occupancies. This direction makes the pooled mean score locally insensitive to errors in the action values. To keep the bets predictable, we estimate this direction using only past episodes and mix over bet sizes along the estimated direction to obtain evidence against each candidate policy value. Since this evidence still depends on the unknown action values, we profile it over a time-uniform confidence set for these values. Finite-sample validity does not require the estimated directions to converge, whereas precision depends on how closely they track the efficient direction.

Our contributions are threefold. First, for logging schedules fixed in advance, we derive the semiparametric efficiency bound \(V_{\pool}\) for finite-horizon OPE. We show that the estimator solving the Bellman moment equations attains this bound (\S~\ref{sec:fixed-sample}). We also derive an exact variance decomposition that isolates the gain from pooling beyond that achieved by marginalizing over histories within each policy. When the pooled occupancy converges, the profile empirical likelihood ratio statistic has a $\chi_1^2$ limit even under adaptive logging. Second, we construct an anytime-valid confidence sequence with finite-sample simultaneous coverage under any predictable logging rule, without requiring knowledge of the logging probabilities or convergence of the pooled occupancy (\S~\ref{sec:sequential}). For the finite betting mixture used in practice, we derive a computable lower bound on the profiled evidence that avoids exact minimization over the unknown action values while preserving this guarantee. Third, we characterize the asymptotic precision of the confidence sequence and connect it to fixed-sample profile empirical likelihood (\S~\ref{sec:bridge}). Under stability conditions, twice the profiled log evidence of a continuous betting mixture has the same local quadratic term as the fixed-sample profile empirical likelihood ratio statistic, up to a $\log n$ penalty independent of the number of unknown action values.
We further show that after $n$ episodes, the resulting confidence sequence has width $2\sqrt{V_{\pool}\log n/n}\,\{1+o_p(1)\}$. Thus, estimating the efficient direction from past episodes has no first-order effect on the width, and the efficiency gains from pooling are retained under continuous monitoring. 

Simulations (\S~\ref{sec:simulations}) demonstrate the efficiency gains from pooling and show that our method typically yields narrower confidence sequences than competing methods while maintaining simultaneous coverage above the nominal level. In replays of language-model routing on MMLU and Multi-IF (\S~\ref{sec:application}), our method can establish with fewer episodes than these methods whether the target policy outperforms or falls short of a reference policy.

\section{Pooled Bellman inference at a fixed sample size}\label{sec:fixed-sample}

\subsection{Problem set-up and Bellman moments}\label{sec:model}

We observe episodes $i=1,2,\ldots$ of length $H\ge1$ with finite state and action spaces $\mathcal S$ and $\mathcal A$. Episode $i$ yields the trajectory
$O_i=(S_{i,0},(A_{i,t},R_{i,t},S_{i,t+1})_{t=0}^{H-1})$, where
$S_{i,t}$, $A_{i,t}$ and $R_{i,t}$ denote the state, action and bounded
reward at step $t$. Let $b_i$ denote the logging policy selected for
episode $i$ and let $\F_{i-1}=\sigma(b_1,O_1,\ldots,b_{i-1},O_{i-1})$ denote the
information from earlier episodes, with $\F_0$ trivial. The logging rule selecting $b_i$ may depend on $\F_{i-1}$. Within episode $i$, the information available before
action $A_{i,t}$ is
$\mathcal H_{i,t}=\sigma(\F_{i-1},b_i,S_{i,0},A_{i,0},R_{i,0},\ldots,S_{i,t})$.
The selected policy draws $A_{i,t}$ with logging probabilities
$b_{i,t}(\cdot\mid\mathcal H_{i,t})$. Write $Z_{i,t}=(S_{i,t},A_{i,t})$.

All logging policies share the same Markov environment. The initial
state satisfies $S_{i,0}\mid\F_{i-1}\sim\nu$. Given $\mathcal H_{i,t}$ and
$A_{i,t}$, the joint law of $(R_{i,t},S_{i,t+1})$ depends only on
$(t,Z_{i,t})$ and is common to all episodes. We write $P_t(\cdot\mid s,a)$ for the transition probabilities.
For a fixed target policy $\pi=\{\pi_t(a\mid s)\}_{t=0}^{H-1}$ and a discount $\gamma\in(0,1]$, let $\E_\pi$ denote expectation for an episode generated by $\pi$. The target policy value is the expected discounted return of $\pi$,
\begin{equation}
\theta_0=\E_\pi\Bigl[\sum_{t=0}^{H-1}\gamma^tR_t\Bigr].
\label{eq:value}
\end{equation}
For $\alpha\in(0,1)$, our goal is to construct a $1-\alpha$ anytime-valid confidence sequence $(\mathcal I_n(\alpha))_{n\ge1}$ for $\theta_0$. Each set is computed from the first $n$ episodes, and the sequence satisfies
\begin{equation}
 \Prb\{\theta_0\in\mathcal I_n(\alpha)\text{ for all }n\ge1\}\ge1-\alpha,
 \label{eq:CSgoal}
\end{equation}
so coverage holds at any data-dependent stopping time.

To express $\theta_0$ through the reward and transition laws shared by all logging policies, let the action value $Q_t^\pi(s,a)$ be the expected discounted return from step $t$ onward when action $a$ is taken in state $s$ and $\pi$ is followed thereafter, and set the state value $V_t^\pi(s)=\sum_a\pi_t(a\mid s)Q_t^\pi(s,a)$ with $V_H^\pi=0$. Then $\theta_0=\E_\nu[V_0^\pi(S_0)]$, and $Q_t^\pi$ satisfies the Bellman equations
\[
 Q_t^\pi(s,a)=\E[R_{i,t}+\gamma V_{t+1}^\pi(S_{i,t+1})\mid Z_{i,t}=(s,a)].
\]
The
Bellman residual
\[\varepsilon_{i,t}=R_{i,t}+\gamma V_{t+1}^\pi(S_{i,t+1})-Q_t^\pi(Z_{i,t})\]
has mean zero given $\mathcal H_{i,t}$ and $A_{i,t}$.

We now turn these Bellman equations into moment conditions. Let $\beta\in\R^K$ collect the action values on the $K$ retained
time--state--action cells, with true vector $\beta_0$. The retained cells are those reachable under $\pi$ from $\nu$.
For a candidate $\beta$, set $v_t^\beta(s)=\sum_a\pi_t(a\mid s)\beta_t(s,a)$,
summing over actions with positive target probability, with $v_H^\beta=0$, and let $c_i$ satisfy $c_i^\top\beta=v_0^\beta(S_{i,0})$. In each retained cell $(t,z)$, the observed Bellman residual is affine in $\beta$, which defines $U_i\in\R^K$ and $A_i\in\R^{K\times K}$ through
\[
 (U_i-A_i\beta)_{t,z}
 =\one\{Z_{i,t}=z\}\{R_{i,t}+\gamma v_{t+1}^\beta(S_{i,t+1})-\beta_t(z)\}.
\]
Stacking $c_i^\top\beta-\theta$ and these residuals gives the Bellman moment functions
\begin{equation}
 G_i(\theta,\beta)=\begin{pmatrix}c_i^\top\beta-\theta\\ U_i-A_i\beta\end{pmatrix}\in\R^{K+1}.
 \label{eq:Gi}
\end{equation}
These moment functions do not involve the logging probabilities. The logging policy affects only which cells are visited, not the conditional law of the reward and next state, so the common initial law and the Bellman equations give, for every $i$ under any predictable logging rule,
\begin{equation}
 \E[G_i(\theta_0,\beta_0)\mid\F_{i-1}]=0.\label{eq:martmoment}
\end{equation}

Let $\bar G_n$, $\bar U_n$, $\bar A_n$ and $\bar c_n$ denote averages over
the first $n$ episodes. When $\bar A_n$ is invertible, solving $\bar G_n(\theta,\beta)=0$ gives
the \emph{Bellman root}
\begin{equation}
\widehat\beta_n=\bar A_n^{-1}\bar U_n,\qquad
 \widehat\theta_n=\bar c_n^\top\widehat\beta_n.
 \label{eq:bellmanroot}
\end{equation}
Equivalently, $\widehat\theta_n$ is the value of $\pi$ in the empirical Markov model that uses the empirical initial-state distribution and pools rewards and transitions across logging policies within each time--state--action cell. With a single logging policy, this is the tabular estimator of \citet{YinWang2020}. 

We next study the efficiency of the Bellman root under pooling and construct a profile empirical likelihood for the policy value. The local quadratic expansion of this likelihood provides a fixed-sample benchmark for the anytime-valid confidence sequence.

\subsection{Pooled occupancy and efficiency}\label{sec:pooled}
We describe the logging design through its episode-level and pooled state--action occupancies,
\[
d_{i,t}^b(z)=\Prb\{Z_{i,t}=z\mid\F_{i-1}\},\qquad
 \bar d_{n,t}^b(z)=\frac1n\sum_{i=1}^n d_{i,t}^b(z).
\]

\begin{assumption}\label{ass:occupancy}
For each $t$, $\bar d_{n,t}^b$ converges in probability to a deterministic limit $d_t^b$, and $d_t^b(z)>0$ on every retained cell.
\end{assumption}

This holds, for example, when logging policies that together cover every retained cell are used in fixed proportions \citep{KallusSaitoUehara2021} or alternate indefinitely. The episode-level occupancies need not converge, and no single logging policy needs to cover every retained cell. Assumption~\ref{ass:occupancy} is needed only for the asymptotic
analysis and is not required for the anytime-valid guarantee
\eqref{eq:CSgoal}.

Let $c=\E(c_i)$, which is common across episodes. By the Markov property, the $(t,z)$ entry of
$\E(A_i\mid\F_{i-1})\beta$ is
$d_{i,t}^b(z)\{\beta_t(z)-\gamma\sum_{s'}P_t(s'\mid z)v_{t+1}^\beta(s')\}$,
so the logging design enters only through the occupancy. Let $A$ denote $\E(A_i\mid\F_{i-1})$ with $d_{i,t}^b$ replaced by the limit $d_t^b$. Since $G_i$ is affine in $(\theta,\beta)$, its average Jacobian does not depend on the parameters, and
\[
 \bar J_n=\begin{pmatrix}-1&\bar c_n^\top\\0&-\bar A_n\end{pmatrix}
 \quad\text{converges in probability to}\quad
 \Gamma=\begin{pmatrix}-1&c^\top\\0&-A\end{pmatrix}.
\]

Because the action values $\beta$ are unknown nuisance parameters, we seek a linear combination of the $K+1$ moments whose limiting Jacobian with respect to $\beta$ vanishes. Let $d_t^\pi(z)=\Prb_\pi(Z_t=z)$ be the target occupancy. Define the pooled direction $\eta\in\R^K$ by
\[
\eta_t(z)=\gamma^t\frac{d_t^\pi(z)}{d_t^b(z)}
\]
on the retained cells, with $\eta_t(z)=0$ elsewhere.

\begin{lemma}\label{lem:adjoint}
Under Assumption~\ref{ass:occupancy}, the matrix $A$ is nonsingular, and the vector $\eta$ is the unique solution to
\begin{equation}
 A^\top\eta=c.\label{eq:adjoint}
\end{equation}
Consequently, with
$\ell=(1,\eta^\top)^\top$,
\begin{gather}
 \ell^\top\Gamma=(-1,0,\ldots,0),\label{eq:orthog} \\
 \ell^\top G_i(\theta_0,\beta_0)
 =V_0^\pi(S_{i,0})-\theta_0+
 \sum_{t=0}^{H-1}\eta_t(Z_{i,t})\varepsilon_{i,t}.\label{eq:efficientscore}
\end{gather}
\end{lemma}

By \eqref{eq:orthog}, estimating the action values has no first-order effect along $\ell$, and \eqref{eq:efficientscore} is the influence function of $\widehat\theta_n$. Write $\sigma_t^2(z)=\E[\varepsilon_{i,t}^2\mid Z_{i,t}=z]$ and
$\sigma_0^2=\Var\{V_0^\pi(S_0)\}$. By successive conditioning, the
initial-value term and the Bellman terms from distinct steps are pairwise
orthogonal given $\F_{i-1}$. At each step, at most one coordinate can be
nonzero. Hence
\begin{equation}
 \E[G_i(\theta_0,\beta_0)G_i(\theta_0,\beta_0)^\top\mid\F_{i-1}]
 =\diag\!\left(\sigma_0^2,\;\{d_{i,t}^b(z)\sigma_t^2(z)\}_{t,z}\right).
 \label{eq:exactdiagonal}
\end{equation}
The average conditional variance of the score \eqref{eq:efficientscore}
therefore converges in probability to
\begin{equation}
 V_{\pool}=\sigma_0^2+
 \sum_t\gamma^{2t}\sum_z\frac{d_t^\pi(z)^2}{d_t^b(z)}\sigma_t^2(z).
 \label{eq:Vpool}
\end{equation}

\begin{proposition}\label{prop:pooledbound}
Suppose Assumption~\ref{ass:occupancy} holds and the logging policies are fixed in advance, each depending only on the history of its own episode. If $\nu$ and the reward
and transition laws are unrestricted apart from the common Markov
structure, the efficient influence function of $\theta_0$ is
\eqref{eq:efficientscore} and the semiparametric efficiency bound is
$V_{\pool}$.
\end{proposition}

Thus no regular estimator of $\theta_0$ has asymptotic variance below $V_{\pool}$ \citep{McNeneyWellner2000}. When all episodes use the same logging policy, this reduces to the Markov efficiency bound of \citet{KallusUehara2020}. With heterogeneous logging policies, the bound depends on them only through the pooled occupancy. Since the reward and transition laws are shared across episodes, as in data fusion \citep{LiLuedtke2023}, the efficient influence function assigns the same weight to Bellman residuals from the same cell, irrespective of the logging policy. Proposition~\ref{prop:pooledbound} therefore identifies $\ell$ as the efficient direction for combining the Bellman moments.

We next quantify the variance cost of replacing the pooled ratio by episode-specific ratios.

\begin{proposition}\label{prop:variancegap}
Suppose the occupancies $d_{i,t}^b$ are deterministic and positive on the retained cells. Let
\[
 \eta_{i,t}(z)=\gamma^t d_t^\pi(z)/d_{i,t}^b(z),\qquad
 \bar\eta_{n,t}(z)=\gamma^t d_t^\pi(z)/\bar d_{n,t}^b(z),
\]
where $\bar d_{n,t}^b$ is the pooled occupancy.
Let $V_{\cur,n}$ and $V_{\pool,n}$ be the average variances of the score \eqref{eq:efficientscore} with $\eta_t$ replaced by $\eta_{i,t}$ and by $\bar\eta_{n,t}$, respectively. Then exactly
\[
V_{\cur,n}-V_{\pool,n}=
 \frac1n\sum_{i=1}^n\sum_{t,z}
 d_{i,t}^b(z)\sigma_t^2(z)
 \{\eta_{i,t}(z)-\bar\eta_{n,t}(z)\}^2\ge0.
\]
Equality holds if and only if $d_{i,t}^b(z)=\bar d_{n,t}^b(z)$ for every $i$ on each cell with $d_t^\pi(z)\sigma_t^2(z)>0$.
\end{proposition}

The gap is a weighted dispersion of the episode-specific ratios
around the pooled ratio. It can be large when the logging policies
provide complementary coverage of the cells visited by $\pi$.
The pooled ratio is the multistep analogue of the mixture ratio
used in importance sampling \citep{OwenZhou2000} and in
single-step OPE \citep{AgarwalEtAl2017}.

\begin{remark}\label{rem:dr}
With the logging probabilities $b_{i,k}(\cdot\mid\mathcal H_{i,k})$ and assuming $b_{i,k}>0$ whenever $\pi_k>0$, the sequential doubly robust (DR) score \citep{JiangLi2016} with
the true $Q^\pi$ is
\[
 \phi_i^{\rm hist}
 =V_0^\pi(S_{i,0})-\theta_0+\sum_{t=0}^{H-1}\gamma^tW_{i,t}\varepsilon_{i,t},
 \qquad
 W_{i,t}=\prod_{k=0}^{t}
 \frac{\pi_k(A_{i,k}\mid S_{i,k})}{b_{i,k}(A_{i,k}\mid\mathcal H_{i,k})}.
\]
Orthogonality of the Bellman residuals across steps gives the mean score variance
\[
 V_{{\rm hist},n}
 =\sigma_0^2+\frac1n\sum_{i=1}^n\sum_{t=0}^{H-1}\gamma^{2t}
 \E\bigl\{W_{i,t}^2\sigma_t^2(Z_{i,t})\bigr\}.
\]
Since $\E[\gamma^tW_{i,t}\mid Z_{i,t}]=\eta_{i,t}(Z_{i,t})$, conditional Jensen's inequality and Proposition~\ref{prop:variancegap} give $V_{\pool,n}\le V_{\cur,n}\le V_{{\rm hist},n}$. The same ordering holds for the limits when fixed logging policies are used in limiting proportions. The second inequality reflects the gain from replacing trajectory weights by marginal occupancy ratios within each logging policy \citep{KallusUehara2020,XieMaWang2019}. The first reflects the additional gain from pooling across logging policies, which Proposition~\ref{prop:variancegap} quantifies.
\end{remark}

\subsection{Bellman profile empirical likelihood}\label{sec:profile}
We construct fixed-sample confidence sets for $\theta_0$ by profile empirical likelihood for the Bellman moments. Define
\[
\mathcal R_n(\theta,\beta)
 =\max\left\{\prod_{i=1}^n(np_i):p_i\ge0,\ \sum_ip_i=1,\ \sum_ip_iG_i(\theta,\beta)=0\right\},
\]
where the value is zero if the constraints are infeasible.  The profile empirical likelihood is
\[
\mathcal R_n^{\prof}(\theta)=\sup_{\beta\in B}\mathcal R_n(\theta,\beta),
\]
for a compact set $B\subset\R^K$. Since the Bellman moments are just identified, $\mathcal R_n^{\prof}$ is maximized at the Bellman root $\widehat\theta_n$ whenever $\widehat\beta_n\in B$. By convex duality \citep{Mykland1995,Owen2001},
\begin{equation}
 -\log\mathcal R_n(\theta,\beta)=\sup_{\lambda}\sum_{i=1}^n\log\{1+\lambda^\top G_i(\theta,\beta)\},
 \label{eq:dual}
\end{equation}
where the supremum is over $\lambda\in\R^{K+1}$ with $1+\lambda^\top G_i(\theta,\beta)>0$ for all $i$. The right-hand side is the log wealth of the best constant bet chosen in hindsight \citep{OrabonaJun2023}. Because this bet depends on the whole sample, the resulting wealth is not a martingale and does not justify optional stopping. In \S~\ref{sec:sequential}, we instead place predictable bets, whose wealth at the true parameters is a martingale and hence yields an anytime-valid confidence sequence.

\begin{assumption}\label{ass:fixed}
The point $\beta_0$ lies in the interior of $B$, $\sigma_t^2(z)>0$ on every retained cell, and either $\sigma_0^2>0$ or $\nu$ is a point mass.
\end{assumption}

Under Assumptions~\ref{ass:occupancy} and~\ref{ass:fixed}, $\bar J_n\xrightarrow{p}\Gamma$ with $\Gamma$ nonsingular by Lemma~\ref{lem:adjoint}, and, by \eqref{eq:exactdiagonal}, the average conditional covariance $n^{-1}\sum_i\E[G_i(\theta_0,\beta_0)G_i(\theta_0,\beta_0)^\top\mid\F_{i-1}]$ converges in probability to the matrix
\[
 \Omega=\diag\!\left(\sigma_0^2,\;\{d_t^b(z)\sigma_t^2(z)\}_{t,z}\right).
\]
This matrix is positive definite if $\sigma_0^2>0$. If $\nu$ is a point mass, then $c_i=c$, the first moment reduces to the constraint $\theta=c^\top\beta$, and the results below hold with $\sigma_0^2=0$.

Define $e_\theta=(1,0,\ldots,0)^\top$ and
\[
\widehat\Omega_n=n^{-1}\sum_iG_i(\widehat\theta_n,\widehat\beta_n)
 G_i(\widehat\theta_n,\widehat\beta_n)^\top,\quad
 \widehat V_n=e_\theta^\top\bar J_n^{-1}\widehat\Omega_n(\bar J_n^{-1})^\top e_\theta.
\]
The next theorem shows that the Bellman root has asymptotic
variance $V_{\pool}$ and that the profile empirical likelihood
ratio statistic is locally quadratic, with a $\chi_1^2$ limit
at the true value.

\begin{theorem}\label{thm:profile}
Under Assumptions~\ref{ass:occupancy} and~\ref{ass:fixed}, let
$V=e_\theta^\top\Gamma^{-1}\Omega(\Gamma^{-1})^\top e_\theta$. Then $\widehat V_n\xrightarrow{p}V=V_{\pool}$,
\begin{align*}
 \sqrt n(\widehat\theta_n-\theta_0)
 &=\frac1{\sqrt n}\sum_{i=1}^n\ell^\top G_i(\theta_0,\beta_0)+o_p(1),\\
 \sqrt n(\widehat\theta_n-\theta_0)&\xrightarrow{d} N(0,V),\\
 -2\log\mathcal R_n^{\prof}(\theta_0)&\xrightarrow{d}\chi_1^2.
\end{align*}
More precisely, for each fixed $\tau<\infty$,
\begin{equation}
 \sup_{|\theta-\widehat\theta_n|\le\tau/\sqrt n}
 \left|-2\log\mathcal R_n^{\prof}(\theta)
 -\frac{n(\theta-\widehat\theta_n)^2}{\widehat V_n}\right|
 \xrightarrow{p} 0.\label{eq:profilequad}
\end{equation}
If, in addition, the logging policies are fixed in advance as in Proposition~\ref{prop:pooledbound}, the estimator $\widehat\theta_n$ in \eqref{eq:bellmanroot} is semiparametrically efficient.
\end{theorem}

Consequently, $\{\theta:-2\log\mathcal R_n^{\prof}(\theta)\le\chi^2_{1,1-\alpha}\}$ is an asymptotic $1-\alpha$ confidence set for $\theta_0$. The Bellman root weights the residuals implicitly through the whole sample, without the logging probabilities. A sequential procedure cannot use the whole sample in this way, so the next section estimates the pooled direction for each episode from the preceding episodes.

\section{Anytime-valid inference}\label{sec:sequential}

\subsection{Construction and validity}\label{sec:construction}
We construct a confidence sequence satisfying \eqref{eq:CSgoal} under any predictable logging rule. To retain the efficiency gains from pooling, we replace the full-sample multiplier in \eqref{eq:dual} by predictable bets along an estimate of the efficient direction identified in \S~\ref{sec:pooled}. For episode $i$, we use a multiplier of the form $\lambda_i(1,\widehat\eta_{i-1}^\top)^\top$, where the scalar $\lambda_i$ and the bounded vector $\widehat\eta_{i-1}\in\R^K$ are $\F_{i-1}$-measurable. Each factor $1+\lambda^\top G_i(\theta,\beta)$ then becomes $1+\lambda_iX_i(\theta,\beta)$, with
\[
X_i(\theta,\beta)
 =(1,\widehat\eta_{i-1}^\top)\,G_i(\theta,\beta)=c_i^\top\beta-\theta+\widehat\eta_{i-1}^\top(U_i-A_i\beta).
\]
By \eqref{eq:martmoment}, $X_i(\theta_0,\beta_0)$ is a martingale difference for every such choice, so the choice of $\widehat\eta_{i-1}$ affects efficiency but not validity. To approximate the pooled direction $\eta$ of Lemma~\ref{lem:adjoint}, we solve a regularized empirical version of \eqref{eq:adjoint},
\begin{equation}
 \widehat\eta_{i-1}
 =\mathcal T_{R_\eta}\!\left[
 \left(\sum_{i'<i} A_{i'}^\top+m I_K\right)^{-1}
 \left(\sum_{i'<i} c_{i'}+m\eta^{\rm init}\right)
 \right],
 \label{eq:etaHat}
\end{equation}
where the regularization parameter $m>0$, the initial vector $\eta^{\rm init}\in\R^K$ and the radius $R_\eta>0$ are fixed in advance, and $\mathcal T_{R_\eta}$ is the projection onto $\{v\in\R^K:\|v\|_2\le R_\eta\}$. With the cells ordered by step $t$, $\sum_{i'<i}A_{i'}^\top+mI_K$ is lower triangular with diagonal entries at least $m$, and hence invertible.

To keep $1+\lambda_iX_i(\theta,\beta)$ positive, we bound $Y_i(\beta)=X_i(\theta,\beta)+\theta$, which does not depend on $\theta$. Fix a compact candidate range $\Theta$ containing $\theta_0$, and assume that $B$ is convex and contains $\beta_0$. Let $\underline y_i$ and $\overline y_i$ be $\F_{i-1}$-measurable bounds with $\underline y_i<\inf\Theta$ and $\sup\Theta<\overline y_i$, such that $\underline y_i\le Y_i(\beta)\le\overline y_i$ for every $\beta\in B$ and every possible outcome of episode $i$.
For $\theta\in\Theta$ and a fraction $f\in[-\rho,\rho]$, where $0<\rho<1$ is fixed, define the predictable bet \citep{WaudbySmithRamdas2024}
\begin{equation}
 \lambda_i(f,\theta)=
 \begin{cases}
 {f/(\theta-\underline y_i)}, & f\ge0,\\
 {f/(\overline y_i-\theta)}, & f<0.
 \end{cases}
 \label{eq:safebet}
\end{equation}
Every factor then satisfies $1+\lambda_i(f,\theta)X_i(\theta,\beta)\ge1-|f|\ge1-\rho$ for all $\beta\in B$. Let $\mu$ be a probability measure on $[-\rho,\rho]$, fixed in advance, and define the evidence
\[
 E_n(\theta,\beta)
 =\int_{[-\rho,\rho]}\prod_{i=1}^n\{1+\lambda_i(f,\theta)X_i(\theta,\beta)\}\,\mu(df).
\]
Since each $\lambda_i(f,\theta)$ is $\F_{i-1}$-measurable and $X_i(\theta_0,\beta_0)$ is a martingale difference, $E_n(\theta_0,\beta_0)$ is a nonnegative martingale with unit mean \citep{RamdasEtAl2023}.

Because $\beta_0$ is unknown and plugging in an estimate would destroy the martingale property, we construct a confidence sequence for $\beta_0$ and take the worst case of $E_n(\theta,\beta)$ over it. For each retained cell $j=(t,z)$, suppose that on $\{Z_{i,t}=z\}$ the Bellman residual $\varepsilon_{i,t}$ lies in a fixed interval $I_j$ of known length $2w_j$. If rewards lie in $[0,R_{\max}]$, one can take $w_j=\bar Q_t/2$, where $\bar Q_t=R_{\max}\sum_{s=t}^{H-1}\gamma^{s-t}$ is the largest possible return from step $t$. For $0<\delta<1$, set
\[
 L_n(\delta)=\log\left(\frac{K\pi^2 n^2}{3\delta}\right),\qquad
 r_n(\delta)=\Bigl(\frac{2L_n(\delta)}n\sum_{j=1}^Kw_j^2\Bigr)^{1/2},
\]
and define the confidence set
\begin{equation}
 \mathcal C_n^\beta(\delta)
 =\left\{\beta\in B:\|\bar U_n-\bar A_n\beta\|_2\le r_n(\delta)\right\}.
 \label{eq:CS}
\end{equation}
When $\bar A_n$ is nonsingular, this set is the intersection of $B$ with an ellipsoid centered at the Bellman root $\widehat\beta_n$.

\begin{lemma}\label{lem:CS}
For any predictable logging rule, $\Prb\{\beta_0\in\mathcal C_n^\beta(\delta)\text{ for every }n\ge1\}\ge1-\delta$. If $\sigma_{\min}(\bar A_n)\ge\kappa_0>0$, then on $\{\beta_0\in\mathcal C_n^\beta(\delta)\}$,
\[
\sup_{\beta\in\mathcal C_n^\beta(\delta)}\|\beta-\beta_0\|_2
 \le \frac{2r_n(\delta)}{\kappa_0}.
\]
\end{lemma}

The resulting profiled evidence is
\begin{equation}
 E_n^{\prof}(\theta)=
 \inf_{\beta\in\mathcal C_n^\beta(\delta)}E_n(\theta,\beta),
 \label{eq:profE}
\end{equation}
with value zero when the set is empty. For $0<\delta<\alpha<1$, with $\delta$ spent on the nuisance confidence sequence, define
\[
 \mathcal I_n(\alpha)=\left\{\theta\in\Theta:
 E_n^{\prof}(\theta)<\frac1{\alpha-\delta}\right\}.
\]
On the simultaneous coverage event of Lemma~\ref{lem:CS}, $\beta_0$ is admissible in \eqref{eq:profE}, so $E_n^{\prof}(\theta_0)\le E_n(\theta_0,\beta_0)$ for every $n$. Applying Ville's inequality \citep{Ville1939,HowardEtAl2021}
to the martingale $E_n(\theta_0,\beta_0)$ and taking a union
bound gives the following result.

\begin{theorem}\label{thm:valid}
For every $0<\delta<\alpha<1$ and any predictable logging rule,
\[
 \Prb\left\{\sup_{n\ge1}E_n^{\prof}(\theta_0)
 \ge\frac1{\alpha-\delta}\right\}\le\alpha.
\]
Consequently, $(\mathcal I_n(\alpha))_{n\ge1}$ satisfies \eqref{eq:CSgoal}.
\end{theorem}

\subsection{Certified computation}\label{sec:certified}
Evaluating \eqref{eq:profE} exactly requires minimizing a nonconvex function over a $K$-dimensional set. A numerical minimizer need not provide a valid lower bound on the profiled evidence. We therefore use a finite betting mixture and a cellwise confidence set for the action values, and construct the confidence sequence from a certified lower bound on the profiled evidence.

For each retained cell $j=(t,z)$, let $N_{n,j}=\sum_{i\le n}\one\{Z_{i,t}=z\}$, and put
\[
 b_{n,j}=\frac{w_j}{n}\sqrt{2N_{n,j}
 \log\!\left(\frac{K\pi^2 N_{n,j}^2}{3\delta}\right)}
 \quad\text{if }N_{n,j}\ge1,\qquad b_{n,j}=0\quad\text{if }N_{n,j}=0.
\]
Define the cellwise confidence set
\begin{equation}
 \mathcal C_{n,\mathrm{cell}}^\beta
 =\{\beta\in B:\ |(\bar U_n-\bar A_n\beta)_j|\le b_{n,j}
 \text{ for all }j\}.
 \label{eq:cellCS}
\end{equation}
Unlike \eqref{eq:CS}, the cellwise bounds adapt to the visit count $N_{n,j}$ of each cell and allow an explicit lower bound on the profiled evidence.

Take $\mu=\sum_{k=1}^J\mu_k\delta_{f_k}$ to be a finite mixture. For a candidate value $\theta$, write $\lambda_{i,k}=\lambda_i(f_k,\theta)$. When the Bellman root $\widehat\beta_n$ exists and lies in $B$, let $x_i=X_i(\theta,\widehat\beta_n)$ and define the certified evidence
\begin{equation}
 \underline E_n(\theta)=\sum_{k=1}^J\mu_k
 \exp\!\left\{\sum_{i\le n}\log(1+\lambda_{i,k} x_i)
 -\psi_{n,k}\right\},
 \label{eq:certifiedE}
\end{equation}
where the computable penalty $\psi_{n,k}\ge0$, given in (S3)
of the Supplementary Material, bounds how much the log evidence of the $k$th bet can fall when $\widehat\beta_n$ is replaced by any $\beta\in\mathcal C_{n,\mathrm{cell}}^\beta$. Otherwise, set $\underline E_n(\theta)=0$. The next proposition shows that the certified evidence never exceeds the exact profiled evidence over the cellwise set, so rejections based on it remain valid.

\begin{proposition}\label{prop:certificate}
Fix $0<\delta<\alpha<1$ and any predictable logging rule. (i) $\Prb\{\beta_0\in\mathcal C_{n,\mathrm{cell}}^\beta\text{ for every }n\}\ge1-\delta$. (ii) For every $n$ and $\theta$, pathwise,
\[
 0\le\underline E_n(\theta)
 \le \inf_{\beta\in\mathcal C_{n,\mathrm{cell}}^\beta}
 \sum_{k=1}^J\mu_k\prod_{i\le n}
 \{1+\lambda_{i,k} X_i(\theta,\beta)\},
\]
the exact profiled evidence over $\mathcal C_{n,\mathrm{cell}}^\beta$, taken to be zero if this set is empty. (iii) Consequently, $\Prb\{\sup_n\underline E_n(\theta_0)\ge1/(\alpha-\delta)\}\le\alpha$.
\end{proposition}

\begin{remark}\label{rem:directional}
At fixed $\beta$, each factor $1+\lambda_{i,k}X_i(\theta,\beta)$ is nonincreasing in $\theta$ for $f_k>0$ and nondecreasing for $f_k<0$, which allows intervals to be obtained from finitely many candidate evaluations. Summing \eqref{eq:certifiedE} separately over $f_k>0$ and $f_k<0$, with the original weights $\mu_k$, gives directional certificates $\underline E_n^{+}(\theta)$ and $\underline E_n^{-}(\theta)$, both zero whenever $\underline E_n(\theta)=0$. Hence $\underline E_n^{+}(\theta)\ge1/(\alpha-\delta)$ excludes all $\theta'\le\theta$, and $\underline E_n^{-}(\theta)\ge1/(\alpha-\delta)$ excludes all $\theta'\ge\theta$. On $\{\beta_0\in\mathcal C_{n,\mathrm{cell}}^\beta\}$, either exclusion of $\theta_0$ forces $E_n(\theta_0,\beta_0)\ge1/(\alpha-\delta)$, preserving the error bound $\alpha$.
\end{remark}

Algorithm~\ref{alg:certified} summarizes the computation. By Proposition~\ref{prop:certificate} and Remark~\ref{rem:directional}, the sequence $\widehat{\mathcal I}_n$ it returns satisfies \eqref{eq:CSgoal}. In practice, the certificate need only be evaluated at monitoring times of interest, leaving $\widehat{\mathcal I}_n=\widehat{\mathcal I}_{n-1}$ at other times.

\begin{algorithm}[!htbp]
\caption{Certified anytime-valid confidence sequence for $\theta_0$}\label{alg:certified}

\begin{algorithmic}
\REQUIRE levels $0<\delta<\alpha<1$, fractions $f_1,\ldots,f_J$ with weights $\mu_1,\ldots,\mu_J$, and a candidate range $\Theta$.
\STATE Set $\widehat{\mathcal I}_0=\Theta$.
\FOR{$n=1,2,\ldots$}
  \STATE Before episode $n$, compute $\widehat\eta_{n-1}$ by \eqref{eq:etaHat} and the bounds $\underline y_n,\overline y_n$.
  \STATE After episode $n$, update $\bar U_n$, $\bar A_n$, $b_{n,j}$ and the Bellman root $\widehat\beta_n$, and set $\widehat{\mathcal I}_n=\widehat{\mathcal I}_{n-1}$.
  \FORALL{selected candidate values $\theta\in\widehat{\mathcal I}_n$}
    \STATE Compute $\underline E_n^{+}(\theta)$ and $\underline E_n^{-}(\theta)$ from \eqref{eq:certifiedE}.
    \STATE If $\underline E_n^{+}(\theta)\ge1/(\alpha-\delta)$, remove all $\theta'\le\theta$ from $\widehat{\mathcal I}_n$.
    \STATE If $\underline E_n^{-}(\theta)\ge1/(\alpha-\delta)$, remove all $\theta'\ge\theta$ from $\widehat{\mathcal I}_n$.
  \ENDFOR
\ENDFOR
\ENSURE the confidence sequence $(\widehat{\mathcal I}_n)_{n\ge1}$ for $\theta_0$.
\end{algorithmic}
\end{algorithm}

\section{Asymptotic precision of the confidence sequence}\label{sec:bridge}
Theorem~\ref{thm:valid} guarantees anytime validity for any predictable sequence of bounded directions. We now study how much of the fixed-sample efficiency gain from pooling is retained under continuous monitoring. For a continuous betting mixture, we establish a local connection with the profile empirical likelihood ratio statistic of \S~\ref{sec:profile} and derive the asymptotic width of $\mathcal I_n(\alpha)$.

Let $\bar X_n(\theta,\beta)=n^{-1}\sum_{i=1}^nX_i(\theta,\beta)$. Then
\begin{equation}
 \bar X_n(\theta,\beta)-\bar X_n(\theta,\beta_0)
 =D_n^\top(\beta-\beta_0),\qquad
 D_n=\frac1n\sum_{i=1}^n\{c_i-A_i^\top\widehat\eta_{i-1}\}.
 \label{eq:Didentity}
\end{equation}
The vector $D_n$ measures the effect of the action values on the average score. If $\widehat\eta_{i-1}$ is replaced by the pooled direction $\eta$ of Lemma~\ref{lem:adjoint}, its limit is $c-A^\top\eta=0$, so the scalar score is insensitive to the action values to first order. The next two assumptions control the error in estimating the pooled direction and the stability of the betting scales.

\begin{assumption}\label{ass:tracking}
The directions $\widehat\eta_{i-1}$ are uniformly bounded and satisfy
\begin{gather*}
 \frac1n\sum_{i=1}^n\E\bigl[\{(\widehat\eta_{i-1}-\eta)^\top(U_i-A_i\beta_0)\}^2\mid\F_{i-1}\bigr]\xrightarrow{p}0,\\
 \sqrt{\log n}\,\|D_n\|_2\xrightarrow{p}0.
\end{gather*}
\end{assumption}
The first condition ensures that estimating the pooled direction has no first-order effect on the normalized sum of scores. Since the nuisance confidence set of Lemma~\ref{lem:CS} has radius of order $(\log n/n)^{1/2}$ under Assumption~\ref{ass:occupancy}, the second condition and \eqref{eq:Didentity} ensure that profiling over this set changes the average score by only $o_p(n^{-1/2})$.

Write $s_i^+(\theta)=\theta-\underline y_i$ and $s_i^-(\theta)=\overline y_i-\theta$ for the scales of the bets in \eqref{eq:safebet}.

\begin{assumption}\label{ass:scales}
For some $\kappa>0$ there are constants $0<s_{\min}\le s_{\max}<\infty$ with $s_{\min}\le s_i^\pm(\theta)\le s_{\max}$ for all $i$ and $|\theta-\theta_0|\le\kappa$, and deterministic constants $s^+,s^->0$ such that
\[
 \frac1n\sum_{i=1}^n\bigl\{|s_i^+(\theta_0)-s^+|+|s_i^-(\theta_0)-s^-|\bigr\}=o_p\bigl((\log n)^{-1/2}\bigr).
\]
\end{assumption}

The following example shows that both assumptions can hold even when the episode-level occupancies do not converge.

\begin{example}\label{ex:alternating}
Suppose the logging rule alternates deterministically between two fixed within-episode logging policies $b^{(1)}$ and $b^{(2)}$, with occupancies $d_t^{(1)}$ and $d_t^{(2)}$ whose average $d_t^b=\{d_t^{(1)}+d_t^{(2)}\}/2$ is positive on every retained cell. The pooled occupancy then converges to $d_t^b$, and $\eta$ is the pooled direction for this limit. With $R_\eta\ge\|\eta\|_2$, the estimator \eqref{eq:etaHat} then satisfies $\E\|\widehat\eta_{i-1}-\eta\|_2^2=O(1/i)$ and $D_n=O_p(n^{-1/2})$, so Assumption~\ref{ass:tracking} holds. If, in addition, $\underline y_i=\underline y(\widehat\eta_{i-1})$ and $\overline y_i=\overline y(\widehat\eta_{i-1})$ for Lipschitz functions $\underline y<\inf\Theta$ and $\overline y>\sup\Theta$ on the radius-$R_\eta$ ball, then Assumption~\ref{ass:scales} holds. The verification is given in \S~S3 of the Supplementary Material.
\end{example}

The next theorem gives a local expansion of the profiled evidence that defines the confidence sequence of Theorem~\ref{thm:valid}.

\begin{theorem}\label{thm:bridge}
Suppose Assumptions~\ref{ass:occupancy}--\ref{ass:scales} hold, $\theta_0$ lies in the interior of $\Theta$, and $\mu$ has a density $\varphi$ on $[-\rho,\rho]$, continuous on $[-\rho,0)$ and on $(0,\rho]$, with positive one-sided limits $\varphi(0-)$ and $\varphi(0+)$. Then for each fixed $\tau<\infty$,
\begin{equation}
 \sup_{|\theta-\theta_0|\le \tau/\sqrt n}
 \left|2\log E_n^{\prof}(\theta)+\log n-C_n(\theta)
 -\frac{n(\theta-\widehat\theta_n)^2}{V}\right|\xrightarrow{p}0,
 \label{eq:bridge}
\end{equation}
where $C_n(\theta)=\log(2\pi/V)+2\log\bigl\{s^+\varphi(0+)\Phi(T_n(\theta))+s^-\varphi(0-)\Phi(-T_n(\theta))\bigr\}$,
$\Phi$ is the standard normal distribution function, $T_n(\theta)=\sqrt n(\widehat\theta_n-\theta)/\sqrt V$ and $V=V_{\pool}$. In particular,
\[
 2\log E_n^{\prof}(\theta_0)+\log n-C_n(\theta_0)
 =-2\log\mathcal R_n^{\prof}(\theta_0)+o_p(1)
 \ \xrightarrow{d}\ \chi_1^2.
\]
\end{theorem}

Near $\theta_0$, $2\log E_n^{\prof}(\theta)$ has the same local quadratic term $n(\theta-\widehat\theta_n)^2/V_{\pool}$ as the profile empirical likelihood statistic $-2\log\mathcal R_n^{\prof}(\theta)$ in \eqref{eq:profilequad}, and the two differ by $\log n-C_n(\theta)$, with $C_n(\theta)$ bounded. The $\log n$ term comes from mixing over the bet size \citep{Robbins1970,HowardEtAl2021}. Because the bets use a single estimated direction, this term does not grow with the number $K$ of action values.

After $n$ episodes, a candidate value $\theta$ is excluded from $\mathcal I_n(\alpha)$ when $E_n^{\prof}(\theta)\ge1/(\alpha-\delta)$. Within $O(n^{-1/2})$ of $\theta_0$,
Theorem~\ref{thm:bridge} shows that the $\log n$ penalty dominates, so with probability tending to one no value in this neighborhood is excluded. The next theorem derives the width by considering distances of order $(\log n/n)^{1/2}$, where the quadratic term balances the penalty.

\begin{theorem}\label{thm:width}
Suppose the conditions of Theorem~\ref{thm:bridge} hold and $0<\delta<\alpha<1$ are fixed. Then the confidence sequence of Theorem~\ref{thm:valid} satisfies
\begin{equation}
 \sup\mathcal I_n(\alpha)-\inf\mathcal I_n(\alpha)
 =2\sqrt{\frac{V_{\pool}\log n}{n}}\,\{1+o_p(1)\}.
 \label{eq:width}
\end{equation}
\end{theorem}

The width in \eqref{eq:width} and the asymptotic width $2z_{1-\alpha/2}\sqrt{V_{\pool}/n}$ of the fixed-sample interval from Theorem~\ref{thm:profile} are both governed by the pooled rather than an episode-specific Markov variance. The pooled variance $V_{\pool}$ is the semiparametric efficiency bound of Proposition~\ref{prop:pooledbound} when the logging policies are fixed in advance. The two widths differ only by a factor of order $\sqrt{\log n}$, which is the price of anytime validity under the continuous betting mixture, while estimating the pooled direction from past episodes has no first-order effect. Thus, the efficiency gains from pooling are retained under continuous monitoring.

\section{Simulation studies}
\label{sec:simulations}
\subsection{Simulation design}\label{sec:sim-design}
We study the efficiency gains from pooling across logging
policies and the extent to which these gains are retained
under continuous monitoring. We hold the Markov environment
and target policy fixed and vary the degree of imbalance
between two logging policies. The target policy value can
be computed exactly. The horizon is $H=2$, the discount factor
is $\gamma=0.9$, and the initial state has distribution $\nu=(0.55,0.45)$.
The state and action spaces are both $\{0,1\}$. The target value is the
expected discounted return $\theta_0=\E_\pi[R_0+\gamma R_1]$. With rows indexed by state and columns by action, the target policy $\pi_t(a\mid s)$, the
mean rewards $r_t(s,a)$ and the first-step transition probabilities $P_0(1\mid s,a)$ to state $1$ are
\[
\begin{gathered}
 \pi_0=\begin{pmatrix}0.72&0.28\\ 0.35&0.65\end{pmatrix},\quad
 \pi_1=\begin{pmatrix}0.60&0.40\\ 0.40&0.60\end{pmatrix},\quad
 r_0=\begin{pmatrix}0.25&0.55\\ 0.45&0.80\end{pmatrix},\quad
 r_1=\begin{pmatrix}0.18&0.50\\ 0.50&0.82\end{pmatrix},\\[2pt]
  P_0(1\mid s,a)=\begin{pmatrix}0.15&0.78\\ 0.68&0.30\end{pmatrix}.
\end{gathered}
\]
The episode ends after the second decision. Each reward equals its mean
plus noise, independent across steps and episodes, taking values
$-0.15$ and $0.15$ with equal probability, so $R_t\in[0,1]$. Bellman recursion
gives $\theta_0=0.8952$. Two logging policies are used. For a parameter $p\in[0.5,1)$, the probabilities of taking action $1$ in states
$(0,1)$ are $(p,1-p)$ for logging policy 1 and $(1-p,p)$ for logging policy 2, and larger $p$
makes their action preferences more different. The selected logging policy is used for both decisions within an episode. Under alternating logging, the two logging policies are used in turn across episodes, starting with logging policy 1.

We also consider feedback-adaptive logging, which favors the logging policy with higher past returns.
Let $\widehat m_{j,i-1}$ denote the smoothed mean discounted return of logging policy $j$ before episode $i$. We select logging policy 1 with probability
\[
 \omega_i=\bigl[\operatorname{expit}\{\zeta(\widehat m_{1,i-1}-\widehat m_{2,i-1})\}\bigr]_{0.15}^{0.85},
\]
where $[x]_a^b=\max\{a,\min(b,x)\}$. With $\zeta=10$ and $p=0.90$, $\omega_i$ converges to $\omega_\infty\approx0.796$, and the pooled occupancy converges to the corresponding mixture of the two occupancies.

\subsection{Fixed-sample inference}\label{sec:sim-fixed}
At a fixed sample size, we compare the Bellman root \eqref{eq:bellmanroot}
with sequential doubly robust (DR) estimation \citep{JiangLi2016}, which weights each Bellman residual by the cumulative importance ratio of the logging policy that generated its episode, as in Remark~\ref{rem:dr}. For both logging designs with $p\in\{0.70,0.80,0.90\}$, we evaluate both estimators on the first $n$ episodes of each dataset for $n\in\{250,750,1500\}$. DR estimates $Q^\pi$ by the same tabular Bellman recursion as the Bellman root. It assigns successive pairs of episodes alternately to two folds and estimates $Q^\pi$ for each fold from the other. The Wald standard error is $\sqrt{\widehat V_n/n}$ for the Bellman root, with $\widehat V_n$ as in \S~\ref{sec:profile}, and the sample standard deviation of the held-out DR scores divided by $\sqrt n$ for DR. Since the two logging policies contribute equally under alternating logging, $V_{\rm hist}$ from Remark~\ref{rem:dr} is the average of their oracle score variances. Each experiment in this subsection uses 700 independent datasets.

\begin{table}[!htbp]
\small
\centering
\setlength{\tabcolsep}{4.5pt}
\caption{
Fixed-sample efficiency and coverage under alternating and feedback-adaptive logging with $\zeta=10$. The theoretical benchmarks are $V_{\pool}$ for the Bellman root and $V_{\rm hist}$ for oracle sequential DR. Monte Carlo variance (MC var.) is $n$ times the sample variance of the estimates across datasets. Coverage and mean width refer to nominal 95\% Wald intervals. In the lower panel, the benchmarks use the limiting selection probability $\omega_\infty$ for each $p$.}
\label{tab:mc-variance}
\begin{tabular}{@{}rr cccc cccc@{}}
\toprule
 & & \multicolumn{4}{c}{Bellman root} & \multicolumn{4}{c}{Sequential DR}\\
\cmidrule(lr){3-6}\cmidrule(l){7-10}
$p$ & $n$ & $V_{\pool}$ & MC var. & Cover. & Width
          & $V_{\rm hist}$ & MC var. & Cover. & Width\\
\midrule
\multicolumn{10}{@{}l}{\textit{Alternating logging}}\\
${0.70}$ & $250$ & ${0.104}$ & ${0.106}$ & ${0.941}$ & ${0.080}$ & ${0.126}$ & ${0.125}$ & ${0.946}$ & ${0.088}$ \\
 & $750$ &  & ${0.091}$ & ${0.963}$ & ${0.046}$ &  & ${0.115}$ & ${0.960}$ & ${0.051}$ \\
 & $1500$ &  & ${0.097}$ & ${0.954}$ & ${0.033}$ &  & ${0.122}$ & ${0.960}$ & ${0.036}$ \\
\addlinespace[.45ex]
${0.80}$ & $250$ & ${0.104}$ & ${0.104}$ & $0.951$ & ${0.080}$ & ${0.170}$ & ${0.163}$ & $0.949$ & ${0.103}$ \\
 & $750$ &  & ${0.114}$ & $0.943$ & ${0.046}$ &  & ${0.174}$ & $0.944$ & ${0.059}$ \\
 & $1500$ &  & ${0.102}$ & $0.944$ & ${0.033}$ &  & ${0.170}$ & $0.941$ & ${0.042}$ \\
\addlinespace[.45ex]
${0.90}$ & $250$ & ${0.105}$ & ${0.110}$ & $0.951$ & ${0.080}$ & ${0.366}$ & ${0.364}$ & $0.933$ & ${0.145}$ \\
 & $750$ &  & ${0.111}$ & $0.944$ & ${0.046}$ &  & ${0.371}$ & $0.947$ & ${0.085}$ \\
 & $1500$ &  & ${0.107}$ & $0.954$ & ${0.033}$ &  & ${0.358}$ & $0.951$ & ${0.061}$ \\
\midrule
\multicolumn{10}{@{}l}{\textit{Feedback-adaptive logging}}\\
$0.70$ & $250$ & $0.111$ & $0.117$ & $0.931$ & $0.082$ & $0.135$ & $0.142$ & $0.947$ & $0.091$ \\
 & $750$ &  & $0.106$ & $0.960$ & $0.047$ &  & $0.137$ & $0.953$ & $0.053$ \\
 & $1500$ &  & $0.112$ & $0.944$ & $0.034$ &  & $0.140$ & $0.940$ & $0.037$ \\
\addlinespace[.45ex]
$0.80$ & $250$ & $0.122$ & $0.127$ & $0.929$ & $0.085$ & $0.199$ & $0.213$ & $0.946$ & $0.110$ \\
 & $750$ &  & $0.113$ & $0.960$ & $0.050$ &  & $0.196$ & $0.943$ & $0.064$ \\
 & $1500$ &  & $0.119$ & $0.954$ & $0.035$ &  & $0.193$ & $0.961$ & $0.045$ \\
\addlinespace[.45ex]
$0.90$ & $250$ & $0.148$ & $0.136$ & $0.941$ & $0.091$ & $0.489$ & $0.497$ & $0.944$ & $0.168$ \\
 & $750$ &  & $0.136$ & $0.960$ & $0.054$ &  & $0.459$ & $0.950$ & $0.099$ \\
 & $1500$ &  & $0.132$ & $0.959$ & $0.038$ &  & $0.474$ & $0.951$ & $0.070$ \\
\bottomrule
\end{tabular}
\end{table}

In the upper panel of Table~\ref{tab:mc-variance}, the Bellman root has lower Monte Carlo variance than sequential DR at every combination of $p$ and $n$. The advantage grows with $p$. At $p=0.90$, the variance of sequential DR is more than three times that of the Bellman root. The Monte Carlo variance of the Bellman root is close to the semiparametric efficiency bound $V_{\pool}$, in agreement
with Proposition~\ref{prop:pooledbound} and Theorem~\ref{thm:profile}. The variance of sequential DR is also close to its oracle benchmark $V_{\rm hist}$. The oracle variances follow $V_{\pool}\le V_{\cur}\le V_{\rm hist}$ as in Remark~\ref{rem:dr}. 
To isolate the gain from pooling beyond marginalization, the gap formula in Proposition~\ref{prop:variancegap} gives $V_{\cur}/V_{\pool}=1.14$, $1.41$ and $2.27$ for $p=0.70$, $0.80$ and $0.90$, close to the Monte Carlo variance ratios $1.19$, $1.42$ and $2.27$ of the corresponding oracle scores at $n=1500$. At $p=0.90$, pooling thus removes more than half of the variance that remains after marginalization.
The Bellman root's Wald intervals are shorter on average in every setting, and both methods have empirical coverage close to 95\%. The lower panel repeats the comparison under feedback-adaptive logging. Theorem~\ref{thm:profile} also covers this design, since its pooled occupancy converges. The Bellman root again has lower variance and shorter Wald intervals in every setting. We also examine the sensitivity of these results to the feedback strength $\zeta$ in \S~S1 of the Supplementary Material.

\begin{figure}[!htbp]
\centering
\includegraphics[width=0.8\linewidth]{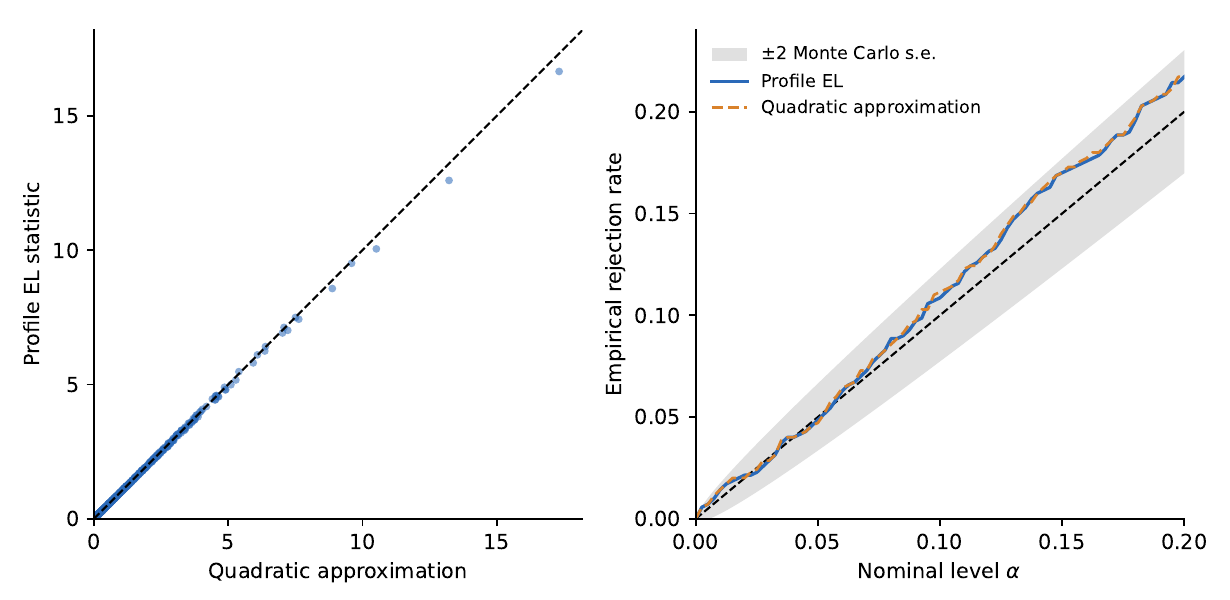}
\caption{Profile EL at $\theta_0$ under alternating logging. \textbf{Left}: profile-EL statistics against their quadratic approximations. \textbf{Right}: empirical rates at which the $\chi^2_1$ tests reject $\theta_0$.}
\label{fig:profileMC}
\end{figure}

To assess the quadratic approximation \eqref{eq:profilequad} and the $\chi^2_1$ calibration in Theorem~\ref{thm:profile}, we simulate datasets under alternating logging with $n=500$ and $p=0.90$. For each dataset, we compute the profile empirical likelihood (EL) statistic at $\theta_0$ by local numerical minimization over the action values, initialized from the Bellman root. In Figure~\ref{fig:profileMC}, the numerically computed statistics are close to the quadratic approximation $n(\widehat\theta_n-\theta_0)^2/\widehat V_n$. Using the $\chi_1^2$ cutoff for a nominal 5\% test, profile EL rejects the true $\theta_0$ in 4.9\% of the datasets and its quadratic approximation in 4.7\%. Across the nominal levels shown, the two rejection curves closely track one another. Thus, the profile empirical likelihood is well approximated by its quadratic expansion and its $\chi^2_1$ calibration is accurate.

\subsection{Anytime-valid inference}\label{sec:sim-sequential}
We compare the confidence sequence of Algorithm~\ref{alg:certified} with the importance-weighted and doubly robust betting confidence sequences of \citet{WaudbySmith2024}, denoted \emph{Betting-IW} and \emph{Betting-DR}, and with Martingale OPE (\emph{MOPE}) \citep{Karampatziakis2021} in terms of simultaneous coverage, width and evidence against false values. These contextual-bandit methods treat each episode as one round and weight it by its trajectory weight $W_{i,H-1}$ as in Remark~\ref{rem:dr}. As an oracle reference, we also include the \emph{true-$Q$ pooled benchmark}, which uses the same bets as our method but evaluates the evidence at the true $Q^\pi$ and is therefore infeasible in practice. We set $\alpha=0.05$ and $\delta=0.01$, so our method and the benchmark reject a value once its evidence reaches $1/(\alpha-\delta)=25$. At each checkpoint, we report the median width of the running intersection over 200 independent runs of 5000 episodes each. Implementation details are given in \S~S1 of the Supplementary Material.

\begin{figure}[!htbp]
\centering
\includegraphics[width=\linewidth]{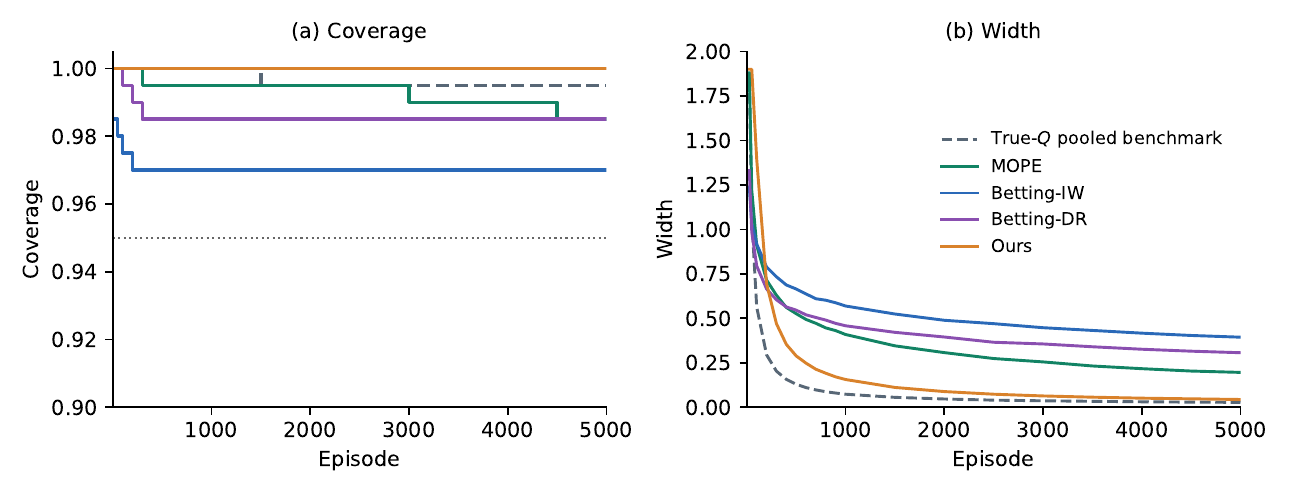}
\caption{Anytime-valid inference under alternating logging. Panels (a) and (b) show simultaneous coverage and median width. The dotted line marks the nominal 95\% coverage.}
\label{fig:sequential}
\end{figure}

Figure~\ref{fig:sequential} shows that under alternating logging with $p=0.90$, simultaneous coverage remains above $95\%$ for all methods, consistent with the guarantee of Proposition~\ref{prop:certificate} for our method.
After an initial period, our sequence has a smaller median width than
all three baselines. The true-$Q$ pooled benchmark gives narrower
intervals, particularly early on, when it can use the true $Q^\pi$ directly and our evidence bound has to hold over the
entire confidence set in \eqref{eq:cellCS}. This gap narrows after the first 100 episodes.
By episode 400, our method and each of the three baselines have rejected
the false value $\theta_0+0.60$ in every run. At $n=5000$, the
evidence against this value is strongest for our method, with a median
$\log E$ of $645$ versus $27$ to $55$ for the baselines. {\S~S1 of the Supplementary Material shows how this evidence accumulates over time.}

\begin{figure}[!htbp]
\centering
\includegraphics[width=\linewidth]{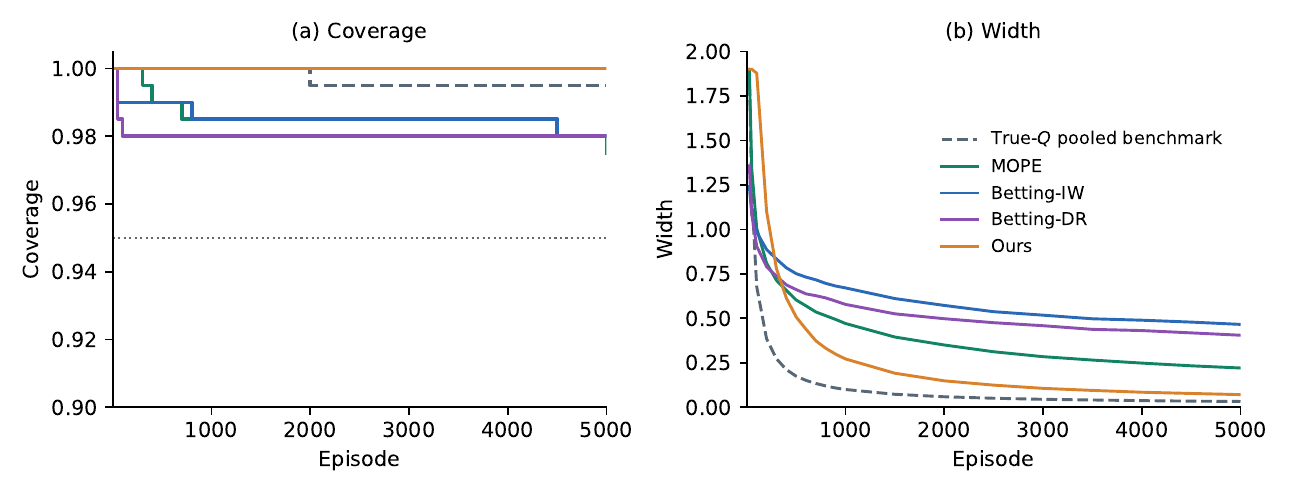}
\caption{Anytime-valid inference under feedback-adaptive logging. Panels (a) and (b) show simultaneous
coverage and median width.}
\label{fig:adaptive-sequential}
\end{figure}

Under feedback-adaptive logging with $p=0.90$ and $\zeta=10$, Figure~\ref{fig:adaptive-sequential} shows that from episode 400 onward our confidence sequence has the smallest median width among the feasible methods. All four methods reject $\theta_0+0.60$ in every run, with our method and MOPE doing so by episode 400 and Betting-DR and Betting-IW by episode 1000. By $n=5000$, our
method has accumulated more evidence against this value, with a median
$\log E$ of $356$ versus $21$ to $46$ for the three baselines.

\begin{figure}[!htbp]
\centering
\includegraphics[width=\linewidth]{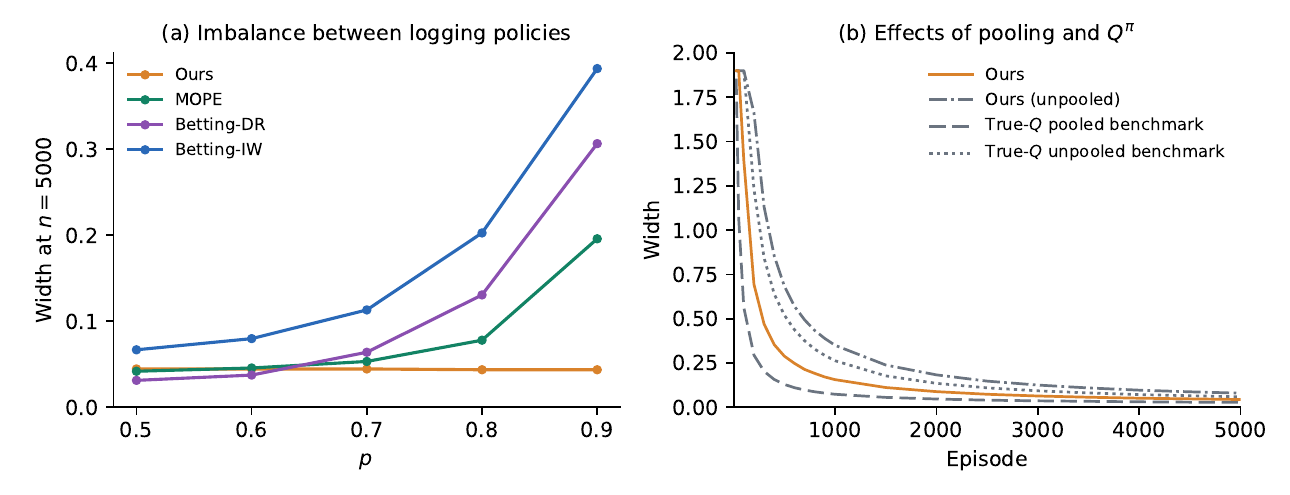}
\caption{Median confidence sequence width under alternating logging.
(a) Sensitivity to the imbalance between the logging policies. (b) Effects of pooling and uncertainty about $Q^\pi$ at $p=0.90$.}
\label{fig:imbalance}
\end{figure}

Figure~\ref{fig:imbalance}(a) shows that the median width of our sequence changes little as the two logging policies' action preferences diverge.
The logging policies favor opposite actions, so state--action pairs that are rare
under one logging policy can still be well represented in the pooled data.
This is consistent with Theorem~\ref{thm:width}, under which the asymptotic width is governed by $V_{\pool}$, and with the small variation in $V_{\pool}$ in the upper panel of Table~\ref{tab:mc-variance}. Without pooling, the baselines rely on the action probabilities of each episode's own logging policy. As $p$ increases, each logging policy rarely takes some actions favored by $\pi$, so their trajectory weights become more variable and their intervals widen, as does $V_{\rm hist}$ in the upper panel of Table~\ref{tab:mc-variance}.

To separate the effects of pooling and uncertainty about $Q^\pi$, Figure~\ref{fig:imbalance}(b) adds unpooled versions of
the two pooled methods in Figure~\ref{fig:sequential}. Ours and Ours
(unpooled) differ only in whether the direction in \eqref{eq:etaHat} is estimated from the past episodes of both logging policies or from each logging policy's own history. The
true-$Q$ benchmarks repeat this comparison with $Q^\pi$ known.
At $n=5000$, pooling reduces the median width from $0.079$ to $0.044$ when $Q^\pi$ is unknown and from $0.059$ to $0.027$ when it is known. Even with $Q^\pi$ unknown, our pooled method has a smaller median width than the unpooled benchmark with $Q^\pi$ known.

\section{Application to LLM routing}\label{sec:application}
Larger language models can produce more reliable responses
but incur higher serving costs.
An escalation policy manages this trade-off by starting with a smaller model and calling a larger one when low confidence or a failed instruction check signals difficulty.
We study OPE of such rules before deployment to assess whether escalation improves expected performance enough to justify its cost. The data come from two logging policies, one favoring each model, with episodes assigned between them by the feedback rule of \S~\ref{sec:sim-design}.
Using pre-recorded responses from Qwen3.5-9B and Qwen3.5-27B \citep{QwenTeam2026Qwen35}, we examine how pooling the two logs affects the precision of anytime-valid inference for a two-step escalation policy on the MMLU dataset \citep{HendrycksEtAl2021MMLU} and a three-turn escalation policy on the Multi-IF dataset \citep{HeEtAl2024MultiIF}.
These responses are recorded under every sequence of model choices, so the value of each target policy is a finite-population mean over the questions or conversations, which we compute exactly, whereas each method observes only the responses along the sequence of model choices sampled by the logging policy.
\S~S2 of the Supplementary Material gives the data and replay details.

\subsection{Confidence-based escalation on MMLU}\label{sec:mmlu}

The Massive Multitask Language Understanding (MMLU) benchmark assesses language models on multiple-choice questions across 57 subjects. We use its $14{,}042$ test questions, each with four choices and a labeled correct answer. A question forms an episode with up to two decisions. The first selects 9B or 27B. If 9B answers first, we observe its confidence score, the largest of its predicted probabilities for the four choices, and then decide whether to keep its answer or call 27B. The reward is one if the final answer is correct and zero otherwise, so the policy value is accuracy. The target policy always starts with 9B and calls 27B when this score is below $0.8$. The state for the second decision is the bin of this score among four bins whose cutoffs include $0.8$, so the target policy depends on the score only through this state. We select the escalation threshold on $2{,}843$ development questions using the criterion in \S~S2 of the Supplementary Material and reserve the remaining $11{,}199$ questions for replay.

To generate the replay logs, the first logging policy starts with 9B with probability $p=0.90$ and keeps its answer with probability $p$ if 9B is used. The second starts with 27B with probability $p$ and escalates with probability $p$ if 9B is used. Each episode is assigned to a logging policy by the feedback rule of \S~\ref{sec:sim-design} with $\zeta=10$.
We draw 200 replay streams of $10{,}000$ questions with replacement from these $11{,}199$ questions. We compare with the baselines in \S~\ref{sec:sim-sequential} and the unpooled version of our method defined there.

\begin{table}[!htbp]
\centering
\caption{Routing performance and confidence sequence widths on MMLU and Multi-IF. Policy values are computed exactly on the questions and conversations used for replay. Widths are medians at $n=10{,}000$.}
\label{tab:llm-routing}
\begin{tabular}{@{}llcc@{}}
\toprule
 & & MMLU & Multi-IF\\
\midrule
\multirow{3}{*}{Policy value} & Always 9B & 0.696 & 0.642\\
 & Escalation policy & 0.847 & 0.652\\
 & Always 27B & 0.864 & 0.710\\
\midrule
\multirow{5}{*}{Median width} & Ours & 0.103 & 0.079\\
 & Ours (unpooled) & 0.146 & 0.312\\
 & MOPE & 0.182 & 0.498\\
 & Betting-IW & 0.442 & 0.670\\
 & Betting-DR & 0.426 & 0.663\\
\bottomrule
\end{tabular}
\end{table}

Table~\ref{tab:llm-routing} shows that the escalation policy, which calls 27B only on low-confidence questions, recovers most of the accuracy gap between always using 9B and always using 27B. It uses $79\%$ of the estimated GPU time of always using 27B. All methods maintain simultaneous coverage above $95\%$. We record the number of questions needed for the lower end of each confidence sequence to exceed the always-9B accuracy of $0.696$, a reference value computed from the complete data. The median first crossing occurs at $3{,}000$ questions for our method and $5{,}000$ for its unpooled version. By $n=10{,}000$, our sequence has crossed in all 200 replays, compared with $62\%$ for MOPE, $9.5\%$ for Betting-DR and $8\%$ for Betting-IW. \S~S2 of the Supplementary Material reports coverage, width and confidence sequence endpoints throughout the replay.

\subsection{Escalation after a failure on Multi-IF}\label{sec:multiif}
Multi-IF tests whether language models follow instructions across successive turns of a conversation. We draw from all $4{,}445$ conversations with three turns for replay. A turn earns a reward of $1/3$ if the response passes the strict instruction check and zero otherwise, so the policy value is the expected fraction of turns that pass. The target policy starts with 9B and uses 27B for all remaining turns after the first failed check. The state at each turn records the preceding model choices and check outcomes. Along paths consistent with the target policy, the check outcomes determine the model choices, leaving seven retained cells.
Each logging policy chooses its preferred model with probability $p=0.90$ at every turn. We otherwise use the same feedback rule and replay design as for MMLU.

\begin{figure}[!htbp]
\centering
\includegraphics[width=\linewidth]{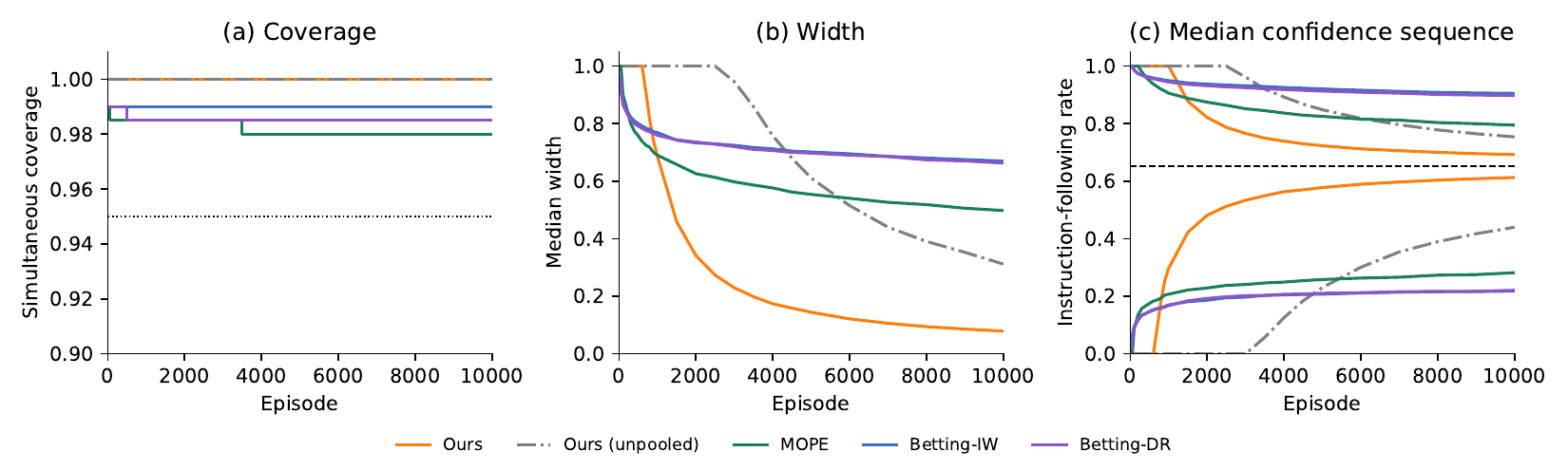}
\caption{Anytime-valid inference for escalation after a failed turn on Multi-IF. Panels (a), (b) and (c) show simultaneous coverage, width and confidence sequence endpoints. The dotted line in (a) marks the nominal 95\% coverage, and the dashed line in (c) marks the target policy value.}
\label{fig:llm-routing}
\end{figure}

Table~\ref{tab:llm-routing} shows that the escalation policy recovers little of the instruction-following gap between the two models. It uses $45\%$ of the estimated GPU time of always using 27B. After a first-turn failure with 9B, the second-turn pass rate remains low for both models, at $12.6\%$ for 9B and $17.4\%$ for 27B. Figure~\ref{fig:llm-routing} shows that all methods maintain simultaneous coverage above $95\%$. At $n=10{,}000$, the median width is {$0.079$} with pooling and $0.312$ without pooling. The model sequence 9B, 27B, 27B, which the target policy follows after a first-turn failure, is more likely under the second logging policy, whereas the sequence 9B, 9B, 27B, which follows a first failure at turn 2, is more likely under the first. Pooling exploits this complementary coverage when estimating the direction in \eqref{eq:etaHat}. By $n=10{,}000$, the upper end of our confidence sequence has fallen below the always-27B value of $0.710$ in Table~\ref{tab:llm-routing} in $98.5\%$ of replays, compared with at most $5\%$ for the other methods, showing before deployment that escalation falls short of always using 27B in instruction following.

On both datasets, we also vary how far the two logging policies diverge, using $p\in\{0.6,0.7,0.8,0.9\}$. \S~S2 of the Supplementary Material shows that our method and its unpooled version have similar widths when the two logging policies are close, but as $p$ increases, the widths of the unpooled version and the three baselines grow much faster than ours. Without pooling, each episode is weighted by its own logging policy, whose ratios become more variable as the policies diverge. This is consistent with Theorem~\ref{thm:width}, under which the asymptotic width of our method is governed by $V_{\pool}$.

\section{Discussion}\label{sec:discussion}

We studied how pooling data across logging policies improves the precision of off-policy evaluation. For logging schedules fixed in advance, we derived the semiparametric efficiency bound and showed that the Bellman root attains it. An exact variance decomposition quantifies the additional gain from pooling after marginalization within each logging policy. We used the pooled direction estimated from past episodes to construct a confidence sequence with finite-sample validity under any predictable logging rule. Under suitable stability and regularity conditions, we linked the profiled evidence for a continuous betting mixture to fixed-sample empirical likelihood and showed that the same pooled variance governs both fixed-sample precision and the asymptotic width of the confidence sequence. Simulations and large language model routing experiments demonstrated that pooling substantially narrows confidence sequences.

An open question is whether the pooled variance can guide adaptive allocation of episodes across logging policies to reach a prescribed width with fewer episodes. It would also be of interest to develop anytime-valid inference for infinite-horizon OPE from a single continuing trajectory under changing logging policies. Another direction is to extend the method to larger state spaces, which will often require function approximation. The challenge there is to retain the gains from pooling in a time-uniform analysis that accounts for both conditional bias in the approximate Bellman residuals and statistical uncertainty in the fitted action values.

\bibliographystyle{biometrika}
\bibliography{references_final}

\end{document}